\documentclass[twocolumn,amsmath,amssymb,nobibnotes,aps,prl,superscriptaddress,reprint]{revtex4-2}
\usepackage{bbm}
\usepackage{amsthm}
\usepackage{braket}
\usepackage{hyperref}
\usepackage{amsmath,amssymb,amsfonts,color,times}
\usepackage{subfigure}
\usepackage[english]{babel}
\usepackage{graphicx} % Required for inserting images
\usepackage{xcolor}
\usepackage{ulem}

\newcommand{\Tr}{\mathrm{Tr}}

\begin{document}
\title{Symmetry constraints on non-Markovian master equations}

\author{Alessandra Colla}
\email{alessandra.colla@physik.uni-freiburg.de}
\affiliation{Institute of Physics, University of Freiburg, Hermann-Herder-Stra{\ss}e 3, D-79104 Freiburg, Germany}
\affiliation{Dipartimento di Fisica ``Aldo Pontremoli'', Universit\`a degli Studi di Milano, Via Celoria 16, I-20133 Milan, Italy}
\affiliation{INFN, Sezione di Milano, Via Celoria 16, I-20133 Milan, Italy}

\author{Andrea Smirne}
\email{andrea.smirne@unimi.it}
\affiliation{Dipartimento di Fisica ``Aldo Pontremoli'', Universit\`a degli Studi di Milano, Via Celoria 16, I-20133 Milan, Italy}
\affiliation{INFN, Sezione di Milano, Via Celoria 16, I-20133 Milan, Italy}

\begin{abstract}
   We characterize the structure and microscopic origin of non-Markovian, time-local master equations that are covariant under a symmetry group. We show that the canonical splitting of the master equation into Hamiltonian and dissipative part obey separate covariance, and discuss the resulting structural constraints on the renormalized Hamiltonian, as well as on the sets of Lindblad operators and their associated rates. We further delineate the properties needed in a microscopic model to imply exact covariance of the reduced dynamics, namely the presence of global symmetries on the system-environment Hamiltonian, and an appropriate choice of environmental initial state. Through illustrative case studies, we show the varying degrees of simplification of the exact time-local master equations depending on their dynamical symmetries, and discuss implications on nonequilibrium thermodynamic quantities.
\end{abstract}

\maketitle

\textit{Introduction. ---} 
The interaction of a quantum system with its environment can often be described by means of Markovian master equations, whose general structure is well established and which provide an accurate description whenever the memory of the environment can be neglected \cite{Breuer2002}. 
However, this is no longer the case, for example, when the system is strongly coupled to its surroundings, or when the latter are structured or relax on time scales comparable with those of the system, so that a proper account of the reduced dynamics calls for non-Markovian dynamical maps and master equations \cite{deVega2017,Rivas2014,Breuer2016,Chruscinski2022}. 
Since a general characterization of the structure of these equations, comparable to the one available in the Markovian case, is still lacking,
it is especially valuable to identify physical principles that can further restrict their form.

Symmetries provide a general principle of this kind. In fact, the requirement that the dynamics be covariant, i.e., that it commute with the action of a given group on the states of the system, directly limits the admissible form of the evolution. The consequences of covariance, and more generally of the presence of symmetries, have been extensively investigated for Markovian evolutions \cite{Holevo1993,Holevo1996,Vacchini2010,Buca2012,Albert2014,Gu2025,Szczygielski2026}, as well as at the level of individual quantum channels \cite{Marvian2014,Lostaglio2015,Memarzadeh2022}. 
Beyond the Markovian regime, on the other hand, covariance has been characterized mainly in some specific, yet relevant, cases, which include Gaussian maps covariant under Galilean transformations \cite{Gasbarri2017}, along with phase-covariant or time-translationally symmetric dynamics \cite{Smirne2016,Teittinen2018,Haase2018,Filippov2020,Dann2022}.

In this paper, we present a general characterization of covariant non-Markovian dynamics for open quantum systems of finite dimension, thus addressing evolutions in which memory effects cannot be neglected. Starting from the covariance of the dynamics, we derive the structural properties that both the Hamiltonian and the dissipative parts of the generator have to satisfy, and we connect them to specific features of the global system-environment Hamiltonian, thus clarifying the microscopic origin of the constraints that covariance imposes on the master equation. As we illustrate by means of some paradigmatic models, the symmetries of the global Hamiltonian can thus be used to identify which terms are allowed in the exact master equation, significantly simplifying its structure even when its explicit derivation is out of reach.\\

\textit{Covariance of time-local master equations. ---}
We consider the standard framework of open quantum systems \cite{Breuer2002},
where the evolution is fixed by a time-dependent dynamical map $\Lambda_t$,
that is a linear, trace-preserving and completely positive map from the set of states of the open system into itself,
$\rho_S(0) \mapsto \rho_S(t) = \Lambda_t[\rho_S(0)]$.
We will always consider a finite $d$-dimensional Hilbert space $\mathfrak{H}_S$ associated with the open system
and denote as $\mathfrak{B}_S$ the set of linear (and hence bounded) operators acting on it
and as $\mathfrak{T}_S \subset \mathfrak{B}_S$ the subset of linear traceless operators.

Given a dynamical map $\Lambda_t$, whose inverse $\Lambda_t^{-1}$ exists, one can formally define the corresponding time-local generator of the dynamics as $\mathcal{L}_t=\dot\Lambda_t \circ \Lambda_t^{-1}$. The latter yields the time-local master equation for the system dynamics,
$\frac{d}{d t}\rho_S(t) = \mathcal{L}_t[\rho_S(t)]$, and the time-dependence of 
the generator allows one to go beyond the semigroup regime \cite{Gorini1976,Lindblad1976}, 
encompassing fully general non-Markovian evolutions \cite{Rivas2014,Breuer2016,deVega2017}. 
The time-local generator can be decomposed into two contributions
\begin{equation} \label{eq:generator-TCL}
\mathcal{L}_t[\rho_S(t)]= \mathcal{H}_t[\rho_S(t)]+ \mathcal{D}_t[\rho_S(t)],
\end{equation}
where the first term represents the coherent part of the dynamics
\begin{equation} \label{eq:ham-part}
\mathcal{H}_t[\cdot]= -\mathrm{i} \left[K_S(t),\cdot\right] \; ,
\end{equation}
given by some hermitian Hamiltonian $K_S(t)=K^{\dagger}_S(t)$, 
while the second term contains dissipative contributions, which, by virtue of trace- and hermiticity-preservation \cite{Gorini1976},
can always be written in the form
\begin{equation} \label{eq:diss-part}
 \mathcal{D}_t [\cdot] = \sum_{\alpha=1}^{d^2-1}\gamma_{\alpha}(t)\Big[L_{\alpha}(t)
  \cdot L_{\alpha}^{\dag}(t) - \frac{1}{2}\big\{L_{\alpha}^{\dag}(t)L_{\alpha}(t),\cdot\big\}\Big] \; \;,
\end{equation}
with $L_{\alpha}(t) \in \mathfrak{B}_S$ linear operators on $\mathfrak{H}_S$ and $\gamma_\alpha(t) \in \mathbb{R}$ real coefficients,
for any $t\geq0$; the negativity of at least one coefficient
on some time interval may indicate non-Markovianity of the dynamics.

The splitting of the generator into the two contributions \eqref{eq:generator-TCL} is not unique \cite{Chruscinski2022}; 
in particular, since any commutator term can be written in the form of eq.~\eqref{eq:diss-part},
the transformations 
\begin{align}\label{eq:transf1}
 \mathcal{H}_t &\longrightarrow  \mathcal{H}_t -i [H'(t), \cdot] \;  \,\,\
 \mathcal{D}_t \longrightarrow  \mathcal{D}_t + i [H'(t), \cdot] \;  
\end{align}
provide us with a possible splitting of $\mathcal{L}_t$, for any hermitian $H'(t)$. 
Indeed, this includes the invariance of the time-local generator under the transformations \cite{Breuer2002}
$L_\alpha(t) \longrightarrow L_\alpha(t) - c_\alpha(t) \mathbbm{1}$
and $K_S(t)\longrightarrow K_S(t) + \sum_{\alpha} \frac{1}{2i} \gamma_{\alpha}(t)  c_\alpha(t) L_\alpha^\dag(t) + h.c.$
as a special case.
Imposing traceless Lindblad operators $L_\alpha(t) \in \mathfrak{T}_S$ at all times in eq.~\eqref{eq:diss-part} identifies a specific splitting of the Hamiltonian and dissipative part, which defines the canonical form for the master equation \cite{Hall2014}. 
Moreover, this is equivalent to choosing, among all possible ones, the dissipator of minimal size according to a specific superoperator norm \cite{Sorce2022}, and is at the basis of the minimal-dissipation approach to define quantum thermodynamical quantities
across all coupling regimes \cite{Colla2022}. 
The resulting form of the Hamiltonian 
can be directly related to the generator
by using, for any orthonormal basis $\{\ket{j}\}_{j=1,\ldots,d}$ of $\mathfrak{H}_S$,~\cite{Colla2025}
\begin{align}\label{eq:K-jk0}
K_S(t) = \frac{1}{2 \mathrm{i} d} \sum_{j,k=1}^d [\ket{j}\!\bra{k},\,\mathcal{L}_t[\ket{k}\!\bra{j}]].
\end{align}

Crucially, the canonical splitting of the time-local generator, along with eq.\eqref{eq:K-jk0}, allows us to infer a direct connection
between the structure of the Hamiltonian and dissipative parts of the generator and the symmetry of the dynamics,
where the latter is understood in terms of the covariance 
of the dynamical map with respect to a unitary representation of a symmetry group \cite{Holevo1996,Vacchini2010,Albert2014}.
Explicitly, we say that a dynamical map $\Lambda_t$ is covariant with respect to a group $G$ when, 
given a unitary representation $U_g$ of $G$, $g \in G$, on $\mathfrak{H}_S$,
one has
\begin{equation}\label{eq:cov}
 \Lambda_t\left[U_g \rho U^\dagger_g \right] =  U_g\Lambda_t\left[ \rho  \right] U^\dagger_g \quad \forall g \in G.
\end{equation}
Indeed, the covariance of the dynamics, for any time $t$, directly translates into the covariance for the time-local generator, that is, 
if the dynamical map $\Lambda_t$ is covariant with respect to a group $G$, so is the time-local generator $\mathcal{L}_t$
(see the Appendix for a proof).

The covariance of the generator $\mathcal{L}_t$ does not necessarily imply that each component $\mathcal{H}_t$ and $\mathcal{D}_t$ are covariant as well; 
on the other hand, 
given a time-local generator \textit{and its canonical decomposition} $\mathcal{L}_t = \mathcal{H}_t + \mathcal{D}_t$, $\mathcal{L}_t$ is covariant 
with respect to the group $G$ if and only if $\mathcal{H}_t$ and $\mathcal{D}_t$ are separately covariant with respect to $G$
(see the Appendix for a proof).
We remark that while the canonical form of the generator implies separate covariance conditions on the coherent and dissipative part, the converse is not true. Indeed, starting from a canonical splitting of the generator and applying a transformation \eqref{eq:transf1} with any $H'(t)$ that is a symmetric operator with respect to $G$ keeps separately covariant contributions, 
but it might break the canonical form of the splitting
by introducing non-traceless Lindblad operators.\\

\textit{Structural consequences for the generator. ---}
The covariance property on the Hamiltonian and dissipative terms of the generator carries significant structural constraints, which follow from the complete reducibility of finite-dimensional unitary representations and Schur's lemma 
applied to the subspaces corresponding to distinct irreducible representations (irreps) \cite{Fulton1991,Savage2017}. 

Decomposing $\mathfrak{H}_S$ into the direct sum of irreps of $G$ and grouping together
the equivalent irreps (i.e. irreps for which there exists an isomorphism between the corresponding representations), 
we have $\mathfrak{H}_S = \bigoplus_{\ell} \mathcal{M}_{\ell}\otimes \mathcal{V}_{\ell}$, 
where the $\mathcal{V}_{\ell}$ carry pairwise inequivalent irreducible representations and $\mathcal M_\ell$ are the corresponding multiplicity spaces. In this decomposition, the unitary representation reads 
$U_g = \bigoplus_{\ell} \mathbbm{1}_{\mathcal{M}_\ell}\otimes U_{g,\ell}$,
so that $[K_S(t), U_g] = 0$ for any $g$ implies by Schur's lemma that 
\begin{equation}\label{eq:kks}
   K_S(t) = \bigoplus_{\ell} K_{\ell}(t)\otimes \mathbbm{1}_{\mathcal{V}_{\ell}}, 
\end{equation}
with the $K_{\ell}(t)$ arbitrary operators on the multiplicity spaces. 
In other terms, $K_S(t)$ has a block-diagonal structure allowing for couplings between subspaces of $\mathfrak{H}_S$ carrying equivalent copies 
of the same irrep, but not between subspaces carrying inequivalent irreps; moreover, within each individual subspace, $K_S(t)$ acts as a multiple of the identity.
As a paradigmatic example \cite{Marvian2014,Lostaglio2015,Smirne2016,Teittinen2018,Haase2018,Filippov2020,Dann2022,Gu2025}, 
in the abelian case where $G=U(1)$, with unitary representation $U_\varphi=e^{i\varphi X}$, $\varphi \in [0, 2 \pi)$, 
this implies that $K_S(t)$ 
is diagonal in the eigenbasis of $X$ if $X$ is non-degenerate, or block-diagonal if $X$ is degenerate.

Moving to the dissipator, it is convenient to consider the following way of writing it.
Given any basis
$\left\{F_{\alpha}\right\}_{\alpha=1,\ldots,d^2-1}$ of $\mathfrak{T}_S$ 
that is orthonormal with respect to the Hilbert-Schmidt scalar product, 
$\mbox{Tr}\left\{F^{\dagger}_{\beta}F_{\alpha}\right\}=\delta_{\alpha \beta}$, we have 
\begin{equation} \label{eq:diss-part-nd}
 \mathcal{D}_t [\cdot] = \sum_{\alpha \beta=1}^{d^2-1}\Gamma_{\alpha \beta}(t)\Big[F_{\alpha}
  \cdot F_{\beta}^{\dag} - \frac{1}{2}\big\{F_{\beta}^{\dag} F_{\alpha},\cdot\big\}\Big] \; \;,
\end{equation}
where the $\Gamma_{\alpha\beta} (t)$ are elements of a $(d^2-1) \times (d^2-1)$ Hermitian matrix $\Gamma(t)$, which we refer to as Kossakowski matrix 
(extending a standard nomenclature in the case of time-independent generators).
Note that the canonical version of Eq.(\ref{eq:diss-part}) is obtained from Eq.(\ref{eq:diss-part-nd}) by diagonalizing the Kossakowski matrix.
Now, the unitary representation $U_g$ on $\mathfrak{H}_S$ induces a unitary representation on $\mathfrak{T}_S$, the adjoint representation,
that is defined by
\begin{equation}
    U_g F_{\alpha} U^{\dag}_g = \sum_{\beta } R_{\beta \alpha}(g) F_\beta,
\end{equation}
where $R_{\beta \alpha}(g)$ are the coefficients of a unitary matrix $R(g)$ (in general different for different elements of the group $g$).
The covariance condition on $\mathcal{D}_t$ is then simply equivalent to the commutativity relation $[\Gamma(t), R(g)] = 0$ for any $g$.
By Schur’s lemma, applied this time to the decomposition into inequivalent irreps of the operator space 
$\mathfrak{T}_S = \bigoplus_{\kappa} \mathcal{N}_{\kappa}\otimes \mathcal{W}_{\kappa}$, 
we can write
\begin{equation}\label{eq:gat}
   \Gamma(t) = \bigoplus_{\kappa} \Gamma_{\kappa}(t)\otimes \mathbbm{1}_{\mathcal{W}_{\kappa}}. 
\end{equation}
Consequently, the number of distinct eigenvalues of the Kossakowski matrix is at most equal to the number $N$
of irreps of the group (counting multiplicities) on $\mathfrak{T}_S$, 
and the Lindblad operators diagonalizing the Kossakowski matrix can be chosen to belong 
to invariant subspaces corresponding to inequivalent irreps,
although they may involve linear combinations of equivalent copies of the same irrep.

For $G=U(1)$ and $U_\varphi=e^{i\varphi X}$, the multiplicities of an irrep on $\mathfrak{T}_S$ are dictated not only by the degeneracy of the spectrum of $X$, but also by the degeneracy of the gaps between the eigenvalues. 
In particular, if $X$ has a non-degenerate spectrum and non-degenerate nonzero gaps, 
the zero-gap irrep occurs with multiplicity $d-1$ and its corresponding Lindblad operators 
are traceless diagonal operators in the eigenbasis of $X$, while
each nonzero-gap irrep occurs only once, and the corresponding Lindblad operators 
can be chosen to connect a single pair of eigenstates $\{\ket{j_x}\}_{j_x}$ of $X$, 
\begin{equation}\label{eq:jk}
    L_{\alpha}(t) = c_{\alpha}(t)\ket{j_x}\bra{k_x}.
\end{equation}

\textit{From global symmetries to local symmetries.---}
Up to now we focused on the symmetries of the open-system dynamics, directly relying on the dynamical maps that govern its evolution.
On the other hand, when such dynamical maps are seen as resulting from a unitary evolution on the system-environment compound, the symmetries of the open-system
dynamics can be traced back to global symmetries.

Explicitly, consider the unitary dynamics $U_{SE}(t)$ acting on $\mathfrak{H}_S \otimes \mathfrak{H}_E$, where $\mathfrak{H}_E$ is the Hilbert space
associated with the environment. For an initial total product state $\rho_{SE}(0) = \rho_S(0)\otimes\rho_E(0)$, 
with $\rho_E(0)$ a fixed initial environmental state, the open-system dynamics is defined by \cite{Breuer2002}
\begin{equation}\label{eq:ltred}
 \Lambda_t[\rho_S(0)] = \mbox{Tr}_{E}\left\{U_{SE}(t)[\rho_S(0) \otimes \rho_E(0)]U^{\dagger}_{SE}(t)\right\}.
\end{equation}
Considering a product unitary representation of the group $G$ on $\mathfrak{H}_S \otimes \mathfrak{H}_E$, $U_g\otimes V_g$, such that 
both the global dynamics is invariant
and the initial environmental state is stationary with respect to it, 
\begin{equation}\label{eq:uvu}
 \left[U_g\otimes V_g,  U_{SE}(t)\right] = 0,\,\,   V_g\rho_E(0)V^{\dagger}_g = \rho_E(0) \quad \forall g\in G,
\end{equation}
then $\Lambda_t$ in Eq.(\ref{eq:ltred}) is covariant with respect to $U_g$, according to Eq.(\ref{eq:cov});
this follows from Eq.(\ref{eq:uvu}) applied to
\begin{align}
&U_g\Lambda_t[\rho_S(0)]U^{\dagger}_g 
= \\
&\mbox{Tr}_{E}\left\{(U_g\otimes V_g) U_{SE}(t)[\rho_S(0) \otimes \rho_E(0)]U^{\dagger}_{SE}(t)
(U^{\dagger}_g\otimes V^{\dagger}_g)
\right\}. \nonumber
\end{align}
Notice that the converse of such a statement has been proven in \cite{Cattaneo2025,Cattaneo2026}, 
where it is shown that, given a map $\Lambda_t$ that is covariant with respect to $U_g$, it is possible to build a finite-dimensional dilation -- that is a finite dimensional $\mathfrak{H}_E$, an initial environmental state $\rho_E(0)$ and a global unitary such that Eq.(\ref{eq:ltred}) holds -- carrying a product representation of the group that satisfies Eq.(\ref{eq:uvu}). 
We remark that the implication from Eqs.(\ref{eq:ltred}) and (\ref{eq:uvu}) to the covariance of the reduced dynamics
holds also in the case of infinite-dimensional $\mathfrak{H}_E$ (see the examples below). 
We further remark that, in principle, $U_g$ and $V_g$ need not strictly be representations of the same group on $\mathfrak{H}_S$ and $\mathfrak{H}_E$; the result carries over if the global system is invariant with respect to $U_g \otimes V_{f(g)}$, with $f$ a map between two groups.

A significant instance of the situation described above occurs when the global dynamics conserves additive quantities 
associated with system and environment operators. 
For simplicity, let us consider a time-independent Hamiltonian, $U_{SE}(t) = e^{-i H_{SE} t}$, and suppose that
\begin{equation}\label{eq:uo}
[H_{SE},O_{S,j}+O_{E,j}]=0,
\end{equation}
while the initial environmental state is invariant under the corresponding environmental transformations,
$[O_{E,j},\rho_E(0)]=0$.
The resulting reduced dynamics thus satisfies
$\Lambda_t\left[e^{i \varphi O_{S,j}}\rho_S e^{-i \varphi O_{S,j}}\right]
=e^{i \varphi O_{S,j}}\Lambda_t\left[\rho_S \right] e^{-i \varphi O_{S,j}}$,
for every $j$ and $\varphi\in \mathbb{R}$,
i.e., $\Lambda_t$ is covariant under the group generated
by the one-parameter subgroups $e^{i \varphi O_{S,j}}$.
In the special case where the global conserved quantity is the energy associated with the system and environment alone,
$O_S + O_E = H_S+H_E$ and
$H_{SE} = H_S + H_E + H_I$ (where $H_I$ describes the system-environment interaction), the reduced open system dynamics
is time-translation symmetric~\cite{Dann2022}.

Beyond its intrinsic conceptual interest, the connection between the global and local symmetries implies that the properties of the coherent and dissipative parts of the generator presented in the previous paragraph can be inferred directly from the Hamiltonian ruling the overall evolution, without explicit knowledge of either the reduced dynamical maps or the master equation.
As a consequence, the very structure of the exact time-local master equation can be constrained relying on global symmetries, 
as we are going to show in the following examples.\\

\textit{$SU(2)$ covariance on two spins. ---} We first consider covariance under a non-commutative group, which heavily constrains the number of free parameters in the master equation.

Consider two two-level systems coupled to each other via isotropic Heisenberg interaction,
as well as collectively coupled to a common spatially isotropic bosonic field,
describing for example two spin-$1/2$ magnetic moments interacting with the quantized magnetic field in free space.
The total Hamiltonian, $H_{SE} = H_S + H_E + H_I$, is thus made up of the following terms:
    \begin{align}
H_S &= \nu \mathbf{S}_1\cdot\mathbf{S}_2 , \quad
H_E = \sum_{k=x,y,z}\sum_{q} \omega_q\, b^\dagger_{q,k} b_{q,k},  \nonumber\\[4pt]
H_I &= \mu \sum_{k=x,y,z} S_{{\rm tot},k}\otimes \mathcal{B}_k, \label{eq:hhh}
\end{align}
with $\mathbf{S}_{{\rm tot}}= \mathbf{S}_1+ \mathbf{S}_2$, 
where $\mathbf{S}_i$ is the spin-angular momentum of the two-level system $i$, 
while $\mathcal{B}_k = \sum_q g_q\big(b_{q,k}+b^\dagger_{q,k}\big)$,
where $b_{q,k}$ and $b^{\dagger}_{q,k}$ are the annihilation and creation operators of the $q$-th mode of the $k$-th field component,
with frequency $\omega_q$; $\nu$ and $\mu$ describe instead the overall coupling strengths between, respectively,
the two spins and the spins and the environment.

The total angular momentum along each axis, $\mathbf{J} = \mathbf{S}_{{\rm tot}} + \mathbf{L}$, where 
${L}_j = -i \epsilon_{jkl}\sum_q b^\dag_{q,k}b_{q,l}$,
is a global additive conserved quantity of the model, $[H_{SE}, J_j] = 0$, $j=x,y,z$.
Taking an initial state of the environment that commutes with each component of $\mathbf{L}$, such as a thermal state, 
thus ensures that the reduced dynamics is covariant with respect to the group generated
by the one-parameter subgroups $e^{-i \varphi S_{{\rm tot},j}}$ (see Eq.~\eqref{eq:uo} and the subsequent discussion),
that is $SU(2)$ represented on $\mathbbm{C}^4$ via $U_{\theta, \hat{n}} = e^{-i \theta (\hat{n}\cdot\mathbf{S}_{{\rm tot}})}$, with $\theta \in [0, 2\pi)$ and $\hat{n}$ any three-dimensional unit vector.

The Hamiltonian $K_S(t)$ is thus constrained by $SU(2)$ covariance to act proportionally to the identity on any triplet state, namely it has the form:
\begin{equation}
    K_S(t) = k(t)\left(\Pi_s -\frac{1}{3} \Pi_t \right) \; ,
\end{equation}
where $\Pi_{s,t}$ are the projectors on the singlet and triplet subspaces, respectively, and is thus -- at most -- a time-dependent rescaling of the bare Hamiltonian $H_S$.

The structure of the dissipator is instead constrained by the representation of $SU(2)$ on the space $\mathfrak{T}_{\mathbb{C}^4}$ of traceless linear operators on $\mathbb{C}^4$. There are three inequivalent irreps, where the operators are separated into transforming as scalars (dimension 1, multiplicity 1,
spanned by the free system Hamiltonian $H_S$), vectors (dimension 3, multiplicity 3) or symmetric traceless rank-2 tensors (dimension 5, multiplicity 1).
Then, the Kossakowski matrix can be written in the block-diagonal form, see Eq.(\ref{eq:gat}),
\begin{equation}
    \Gamma(t) = \gamma_S(t) \mathbf{I}_1 \oplus \left(\Gamma_V(t) \otimes \mathbf{I}_3 \right) \oplus \gamma_T(t) \mathbf{I}_5 \; .
\end{equation}
The matrix $\Gamma_V(t)$ is three-dimensional (it mixes the three subspaces pertaining to the equivalent vector irreps), thus once diagonalized it will give at most three independent rates, confirming that the number of independent rates in the dissipator is equal to the number of irreps on linear superoperators restricted to traceless operators, namely $N= 1+(1\times3)+1 = 5$.

In the model considered, however, we can also exploit a further conserved quantity, that is referred to the open-system only: 
$S_\mathrm{tot}^2$ is in fact globally conserved -- it commutes with both $H_S$ and $H_I$ -- 
and thus also locally conserved by the reduced dynamics, i.e. it is associated with a strong symmetry of the latter \cite{Buca2012,Gu2025}.
Since $S_\mathrm{tot}^2$ discriminates singlet states from triplet states, it implies that the singlet and triplet subspaces are completely decoupled in the reduced dynamics, thus reducing the dimensionality of the matrix 
and collapsing the vector irrep of $SU(2)$ to a single subspace, made of the total spin components; 
see the Appendix for more details. Therefore, the final dissipator is 
\begin{align} \nonumber
\mathcal{D}_t[\rho] =& \gamma_S(t) \left(L_S \rho L_S - \frac{1}{2}\{L_S^2,\rho\}\right) + \\ \nonumber
&+ \gamma_V(t) \sum_k \left({S}_{{\rm tot},k} \rho {S}_{{\rm tot},k} - \frac{1}{2}\{{S}_{{\rm tot},k}^2,\rho\}\right) + \\
& +\gamma_T(t) \sum_n \left(L_n \rho L_n - \frac{1}{2}\{L_n^2,\rho\}\right),
\end{align}
where $L_S=  2 H_S/ (\sqrt{3}\nu)$ and $L_n$ are operators in the tensor subspace, which is spanned by linear combinations
of transitions among triplet states orthogonal to the ${S}_{{\rm tot},k}$ components.\\

\paragraph{Spin-boson model. ---}
We now consider the paradigmatic spin-boson model \cite{Leggett1995} 
and show that the discrete symmetry characterizing its global Hamiltonian sets some nontrivial constraints on the (unknown) exact reduced
master equation; in the Appendix we further consider qutrit-boson models \cite{Paspalakis1998,Zeng2019}.

Hence, take a two-level system interacting with a single bosonic environment via the total Hamiltonian 
\begin{align}
  H &= \omega_0 \sigma_z +\int d\omega \omega a^{\dagger}_\omega  a_\omega  + \sigma_x \otimes\int d\omega \lambda(\omega)(a_\omega+a^{\dagger}_\omega),\label{eq:hsb}
\end{align}
where the $\sigma_i$, $i=x, y, z$, are the Pauli matrices, $a_\omega$ and $a^\dagger_\omega$ the annihiliation and creation operators
of the mode with frequency $\omega$, $\omega_0$ the free frequency of the two-level system, 
$\lambda(\omega)$ the coupling strength of the latter with the mode $\omega$.

The fact that the spin free Hamiltonian and coupling operators are along orthogonal directions, i.e. we have a transversal coupling \cite{Chaves2013}, ensures parity symmetry of the overall evolution \cite{Braak2011}, according to
\begin{equation}
\left[\sigma_z \otimes
(-1)^{N_E}, e^{-i H t}\right] = 0,\,\,\,N_E=\int d\omega a^{\dagger}_\omega  a_\omega.
\end{equation}
This implies that, for any initial environmental state $\rho_E(0)$ that is stationary with respect to 
$N_E$, i.e., any state diagonal in the Fock basis, 
the reduced dynamical map $\Lambda_t$ defined by Eq.(\ref{eq:ltred}) is $\mathbb{Z}_2$-covariant,
$\left[(\sigma_z)^g, \Lambda_t\right] = 0$, for $g \in \left\{0, 1 \right\}$.
As a consequence, the coherent part of the generator $K_S(t)$ has to be diagonal in the eigenbasis of $\sigma_z$, thus resulting (at most)
in a renormalization of the free frequency of the system, 
$K_S(t) =(\omega_0 +\omega_r(t)) \sigma_z$. 
The unitary representation of $\mathbb{Z}_2$ on $\mathfrak{T}_{\mathbb{C}^2}$ has one invariant subspace, spanned by $\sigma_z$,
and two copies of irreps where the adjoint action of $\sigma_z$ leads to a change of sign, which are spanned by,
respectively, $\sigma_x$ and $\sigma_y$.
From Eq.(\ref{eq:gat}), we then have (up to) 3 rates associated with Lindblad operators given by
$\sigma_z$ and two orthonormal combinations of $\sigma_x$ and $\sigma_y$.
These results not only confirm the structure of the coherent contribution derived in \cite{Colla2025,Colla2025b} 
through an exact recursive expansion, but also constrain the dissipative part. 
In particular, they rule out the validity at arbitrary coupling strength of the master equation derived in \cite{Ferialdi2017}; 
see also \cite{Ferialdi2017b}.

Notice that looking instead at the Jaynes-Cummings form of the coupling -- obtained, for example, applying the
rotating-wave approximation to Eq.(\ref{eq:hsb}) --
\begin{equation}
  H_{\rm{JC}} = \omega_0 \sigma_z +\int d\omega \omega a^{\dagger}_\omega  a_\omega  + (\sigma_+ \otimes \int d\omega \lambda(\omega)a^{\dagger}_\omega + h.c.),\label{eq:hsbc}
\end{equation}
with $\sigma_{\pm} =\frac{1}{2}(\sigma_x \pm i \sigma_y)$ the raising and lowering operators, we recover
a continuous symmetry.
In this case, the total number of excitations $N =\sigma_+ \sigma_- + N_E$
is preserved, i.e. it satisfies Eq.(\ref{eq:uo}), so that for an initial environmental state that is diagonal in the Fock basis,
one has covariance of the reduced dynamics with respect to the $U(1)$ group generated
by $e^{i \varphi \sigma_+ \sigma_-}$; indeed, two-level system
phase-covariant master equations have been fully characterized explicitly \cite{Smirne2016,Teittinen2018,Haase2018,Chruscinski2022}. \\

\textit{First-law thermodynamic quantities. ---} 
Deriving the structural properties of the generator in the canonical, or minimal-dissipation, form of the master equation
has the additional advantage that they can be directly translated into significant properties associated with thermodynamical laws.
Following the approach of \cite{Colla2022}, in fact, the first law of thermodynamics for the open system can be written as $\dot U_S(t) = \dot W_S(t)+\dot Q_S(t)$, where the internal energy is given by the expectation value of the renormalized minimal-dissipation Hamiltonian $U_S(t)=\Tr\{K_S(t)\rho_S(t)\}$; the work and heat contributions are given by, respectively, $\dot W_S(t)=\Tr\{\dot K_S(t)\rho_S(t)\}$ and $\dot Q_S(t)=\Tr\{K_S(t)\dot\rho_S(t)\}$.

For covariant dynamics, these quantities turn out to be entirely determined by specific properties of the initial system state. Indeed, looking at internal energy and using the fact that the minimal-dissipation Hamiltonian commutes with the action of the group, we can see that
\begin{equation}
    \Tr\{K_S(t)\Lambda_t[\rho_S(0)]\} = \Tr\{K_S(t)\Lambda_t[U_g\rho_S(0)U_g^\dag]\} \;,
\end{equation}
namely that all initial states that are connected by a group symmetry transformation (i.e. they lie in the same orbit) have exactly the same energy; this is also true for heat and work, for the same reason. As a consequence, all initial states that have the same twirl \cite{Bartlett2007,Lostaglio2019}, i.e.
\begin{equation}
    \mathcal{G}[\rho] = \int_G d\mu_g U_g \rho U_g^\dag
\end{equation}
with Haar integration (or uniform sum for discrete groups), have the same first-law thermodynamic quantities at all times.

For the considered examples, this means that such thermodynamic quantities are only sensitive to, respectively, singlet and triplet populations
in the $SU(2)$-covariant dynamics on two spins, and $\sigma_z$ populations in the $U(1)$-covariant and parity-covariant
qubit dynamics.\\

\textit{Conclusions. ---} 
We have investigated under what extent exact, non-Markovian open-system dynamics are covariant at all times under a given symmetry group. 
This is ensured whenever the system-environment Hamiltonian is invariant under a global symmetry transformation and the environment is initially in an invariant state. The canonical form of the time-local generator splits into separately covariant coherent and dissipative contributions, allowing one to apply Schur’s lemma to both the effective Hamiltonian of the reduced system and the time-dependent Kossakowski matrix of the dissipator and revealing strong constraints on their structure. 
The ensuing simplifications are illustrated in relevant cases, ranging from the $\mathbb{Z}_2$-symmetric spin-boson model 
to the strongly constrained $SU(2)$-covariant dynamics of two spins interacting with an isotropic environment.

These results are directly relevant for investigating non-Markovian features, such as information backflow and the divisibility properties of the dynamics, and can simplify key open-system calculations, as shown for energy, heat, and work. Looking ahead, these structural constraints may prove useful for perturbative master equations, both to streamline their derivation and to assess how approximations preserve or alter the underlying symmetries; they may likewise affect open-system statistics and multi-time correlations, as observed in \cite{Luppi2026}.

\textit{Acknowledgments. ---} The authors thank Marco Cattaneo for interesting discussions and useful comments about an early version of the manuscript. This work was supported by the DFG funded Research Training Group ``Dynamics of Controlled Atomic and Molecular Systems'' (RTG 
2717), and the COST Action CA23115, “Relativistic Quantum Information.”

\newpage

\appendix

\renewcommand{\theequation}{A\arabic{equation}} 
\setcounter{equation}{0}

\section{Proofs}
We prove here the statements of the second paragraph of the paper.

We first show that if a dynamical map $\Lambda_t$ is covariant with respect to a group,
so is its time-local generator $\mathcal{L}_t = \dot\Lambda_t \circ \Lambda_t^{-1}$.
\begin{proof}
Since the composition of two covariant maps is also covariant and $\mathcal{L}_t = \dot\Lambda_t \circ \Lambda_t^{-1}$, it is sufficient to show that $\Lambda_t$ implies that its derivative and inverse are covariant. 

%The ``if'' part is trivial, since the composition of two covariant maps is also covariant. \ac{}{Shall we mention/write the time ordering}

%\ac{}{For the ``only if'' part, one first notices that the covariance} of 
The covariance of the derivative follows from that of $\Lambda_t$ by differentiating \eqref{eq:cov} with respect to time. 
As for the inverse, for any $g\in G$ it holds
\begin{align}
    \Lambda^{-1}_t\left[U_g \rho U^\dagger_g \right] = \rho' &\iff \rho =  \Lambda_t\left[U^\dagger_g \rho' U_g  \right] \\\nonumber &\iff \rho' = U_g\Lambda^{-1}_t\left[ \rho  \right] U^\dagger_g \; .
\end{align}
\end{proof}

Next, we prove that 
given a time-local generator and its canonical decomposition, $\mathcal{L}_t = \mathcal{H}_t + \mathcal{D}_t$, $\mathcal{L}_t$ is covariant 
with respect to the group $G$ if and only if $\mathcal{H}_t$ and $\mathcal{D}_t$ are separately covariant with respect to $G$.
\begin{proof}
The ``if'' implication is trivial. 

For the ``only if'' implication, 
for any $g\in G$, consider the spectral decomposition of the unitary operator $U_g$ for which covariance \eqref{eq:cov} holds:
\begin{equation}\label{eq:eigenU}
 U_g = \sum_{j_g} e^{i \theta_{j_g}} \ket{j_g}\!\bra{j_g} \;.
\end{equation}
Then, employing eq.~\eqref{eq:K-jk0} using the basis $\{\ket{j_g}\}_{j_g}$,
    \begin{align}\label{eq:K-jk}
K_S(t) = \frac{1}{2 \mathrm{i} d} \sum_{j,k=1}^d [\ket{j_g}\!\bra{k_g},\,\mathcal{L}_t[\ket{k_g}\!\bra{j_g}]],
\end{align}
one finds that $U_g K_S(t) U_g^\dag = K_S(t)$.
Since this holds for all $g \in G$ and for all times, this implies that $\mathcal{H}_t$, and therefore also $\mathcal{D}_t$, is covariant with respect to $G$.
\end{proof}

\section{Covariance under $SU(2)$}
Here we discuss two examples of microscopic dynamics where the reduced dynamics is covariant under the non-commutative group $SU(2)$. 

\subsection{$SU(2)$ on $\mathbb{C}^2$}
Let us start with the simple example of a two-level open system and an environment made of a spatially isotropic bosonic field,
describing for example a spin-$1/2$ magnetic moment interacting via dipole coupling with the quantized magnetic field in free space:
\begin{align}
H_E &= \sum_{k=x,y,z}\sum_{q} \omega_q\, b^\dagger_{q,k} b_{q,k}, \\[4pt]
H_I &= \mu \sum_{k=x,y,z} \sigma_{k}\otimes \mathcal{B}_k ,
\end{align}
where the spin bare Hamiltonian is zero and the environmental interaction operator is
\begin{equation}\label{eq:bk}
      \mathcal{B}_k = \sum_q g_q\big(b_{q,k}+b^\dagger_{q,k}\big),
\end{equation} 
where $b_{q,k}$ and $b^{\dagger}_{q,k}$ are the annihilation and creation operators of the $q$-th mode of the $k$-th field component,
with frequency $\omega_q$; $\mu$ is the overall spin-environment coupling strength.
The total angular momentum is conserved: explicitly, given the 
spin angular momentum in the direction $j$, $S_j = \frac{\sigma_j}{2}$, and the environmental angular momentum
\begin{equation}\label{eq:lj}
    {L}_j = -i \epsilon_{jkl}\sum_q b^\dag_{q,k}b_{q,l} \; ,
\end{equation}
we have
\begin{equation}
    [H_{SE}, S_j + L_j] = 0 \quad j=x,y,z.
\end{equation}
We are thus in the situation of additive conserved quantities, see Eq.(\ref{eq:uo}).
Thus, for any initial environmental state commuting with each $L_j$, such as a thermal state, the reduced dynamics is covariant with respect to 
the group generated
by the one-parameter subgroups $e^{-i \varphi S_j}$, that is,
$SU(2)$ represented on $\mathbb{C}^2$ via $U_{\theta, \hat{n}} = e^{-i \theta (\hat{n}\cdot\boldsymbol{S})}$, with $\theta \in [0, 2\pi)$, $\hat{n}$ any three-dimensional unit vector and $\boldsymbol{S}$ the vector with components $S_j$, $j=x,y,z$.

Since $SU(2)$ is irreducible on $\mathbb{C}^2$, the effective Hamiltonian $K_S(t)$ needs to act as a multiple of the identity. With the requirement of traceless Hamiltonians, this means that there is no Hamiltonian part in the generator.
As for the dissipator, the adjoint representation of $SU(2)$ on the space $\mathfrak{T}_{\mathbb{C}^2}$ of traceless-linear operators on $\mathbb{C}^2$ 
%namely $\mathcal{B}(\mathbb{C}^2)\cong \mathbb{C}^{4}$, 
%partitions it into the trivial subspace of the identity (associated to the trivial irrep) and 
%into a three-dimensional subspace (spanned by the three Pauli matrices). Since the identity is removed from the set of operators in the dissipator (it is not traceless), 
is irreducible,
so that the dissipator has one unique rate according to Schur's lemma and the Kossakowski matrix acts as a multiple of the identity on the three-dimensional subspace $\mathfrak{T}_{\mathbb{C}^2}$. Explicitly, the dissipator can be written as:
\begin{equation}
    \mathcal{D}_t[\rho] = \gamma(t) \sum_j (\sigma_j \rho \sigma_j - \rho ) \; ;
\end{equation}
notice that, in this case, the covariance constraints impose the dynamics to be unital for all initial temperatures of the bath.

\subsection{$SU(2)$ on $\mathbb{C}^4$}
Let us now take two two-level systems coupled among each other via isotropic Heisenberg interaction
%, an environment made of bosonic modes associated to three different axes, and an isotropic coupling of the total system spin to each direction of the environment. 
and collectively coupled to a common isotropic bosonic field. 
The total Hamiltonian is thus made up of the following terms (compare with Eq.(\ref{eq:hhh})):
    \begin{align}
H_S &= \nu \mathbf{S}_1\cdot\mathbf{S}_2 , \\
H_E &= \sum_{k=x,y,z}\sum_{q} \omega_q\, b^\dagger_{q,k} b_{q,k}, \\[4pt]
H_I &= \mu \sum_{k=x,y,z} S_{{\rm tot},k}\otimes \mathcal{B}_k, 
\end{align}
with $\mathbf{S}_{{\rm tot}}= \mathbf{S}_1+ \mathbf{S}_2$, and the common environmental interaction operator is defined as
in Eq.(\ref{eq:bk}).
%\begin{equation}
 %     \mathcal{B}_k = \sum_q g_q\big(b_{q,k}+b^\dagger_{q,k}\big).
%\end{equation}
%Taking an initial state of the environment which commutes with each component of $\mathbf{L}$, such as a thermal state, ensures that the reduced dynamics is covariant with respect to $SU(2)$, represented on $\mathbb{C}^4$ via $U_{\theta, \hat{n}} = e^{-i \theta (\hat{n}\cdot\mathbf{S}_{{\rm tot}})}$, with $\theta \in [0, 2\pi)$, $\hat{n}$ any three-dimensional unit vector.

Now, consider the singlet- triplet-state basis for the system's Hilbert space, namely 
\begin{align}
    &\ket{s} = \frac{1}{\sqrt{2}}(\ket{\uparrow \downarrow}- \ket{\downarrow \uparrow}) \\ 
    &\ket{t_0} = \frac{1}{\sqrt{2}}(\ket{\uparrow \downarrow}+ \ket{\downarrow \uparrow}) \\
    &\ket{t_+} = \ket{\uparrow \uparrow} \; , \quad \quad
    \ket{t_-} = \ket{\downarrow \downarrow} \; .
\end{align}
Here, the system quantity $S_\mathrm{tot}^2$ is globally conserved -- it commutes with both $H_S$ and $H_I$ -- 
%and is thus a strong symmetry of the reduced dynamics. 
and thus also locally conserved by the reduced dynamics.
Since $S_\mathrm{tot}^2$ discriminates singlet states from triplet states ($S_\mathrm{tot}^2\ket{s}=0$, $S_\mathrm{tot}^2\ket{t_m}= \ket{t_m}$ $\forall m=0,+,-$), this conserved quantity implies that the singlet and triplet subspaces are completely decoupled in the reduced dynamics. We shall keep this in mind for later, when we look at the dissipator structure.

A global additive conserved quantity is the total angular momentum along each axis:
\begin{equation}
    \mathbf{J} = \mathbf{S}_{{\rm tot}} + \mathbf{L} \; ,
\end{equation}
where ${L}_j$ is defined as in Eq.(\ref{eq:lj}).
Taking an initial state of the environment which commutes with each component of $\mathbf{L}$, such as a thermal state, ensures that the reduced dynamics is covariant with respect to $SU(2)$, represented on $\mathbb{C}^4$ via 
$U_{\theta, \hat{n}} = e^{-i \theta (\hat{n}\cdot\mathbf{S}_{{\rm tot}})}$, with $\theta \in [0, 2\pi)$, $\hat{n}$ any three-dimensional unit vector.

The effective Hamiltonian $K_S(t)$ must commute with every such unitary. On $\mathbb{C}^4$, this representation of $SU(2)$ partitions the space through one copy of a one-dimensional irrep, associated to the singlet state, and one copy of a three-dimensional irrep associated to the triplet states. By Schur's lemma, therefore, $K_S(t)$ must, at all times, act proportional to the identity on each of these subspaces. 
Defining with $\Pi_s$ and $\Pi_t$ the projectors on, respectively, the singlet and the triplet subspaces, the Hamiltonian has the form:
\begin{equation}
    K_S(t) = k(t)\left(\Pi_s -\frac{1}{3} \Pi_t \right) \; ,
\end{equation}
namely it is at most a time-dependent rescaling of the bare Hamiltonian $H_S = \nu \mathbf{S}_1\cdot\mathbf{S}_2= -\frac{3}{4}\nu\left(\Pi_s -\frac{1}{3} \Pi_t \right) $. Notice that this structure, which decouples singlet states from triplet states, is a consequence of $SU(2)$ covariance
and it is indeed compatible with the conservation of $S_\mathrm{tot}^2$.
%The further strong symmetry previously mentioned is compatible with this structure and does not impose additional constraints. 

Let us now look at the structure of the dissipator. To do so, we have to consider the adjoint representation of $SU(2)$ 
on the 15-dimensional space $\mathfrak{T}_{\mathbb{C}^4}$ of traceless linear operators on $\mathbb{C}^4$.
%, namely $\mathcal{B}(\mathbb{C}^4)\cong \mathbb{C}^{16}$. 
%To explicitly see its partition, it is useful to consider a basis of operators given by the 12 operators 
%$\ket{\alpha}\!\bra{\beta}$ 
%with $\alpha,\beta \in \{s, t_0, t_+, t_-\}$, for $\alpha \neq \beta$,
%along with a 3-dimensional basis on the subspace of traceless operators diagonal in the singlet/triplet basis. 
There are three inequivalent irreps, which partition $\mathfrak{T}_{\mathbb{C}^4}$ as follows:
\begin{enumerate}
    \item \textbf{scalars (S), or spin-0 representation:} a single one-dimensional subspace, associated with the trivial representation
     that does not modify the operators under any collective rotation; the only invariant traceless operators are all multiple of the Hamiltonian
     $H_S$.
     \item \textbf{vectors (V), or spin-1 representation:} three three-dimensional subspaces, each associated with triples of operators
     transforming as vectors under collective rotations. The operators defining these subspaces are:
    \begin{itemize}
        \item the $t \mapsto s$ transitions $\ket{s}\!\bra{t_m}$, $m=0,+,-$
        \item the $s \mapsto t$ transitions $\ket{t_m}\!\bra{s}$,  $m=0,+,-$
        \item the three components of total spin, $S_{\mathrm{tot},k}$,  $k=x,y,z$
    \end{itemize}
    \item \textbf{tensors (T), or spin-2 representation:} a single five-dimensional subspace associated to a 
    symmetric traceless rank-2 tensor irrep of $SU(2)$. The operators are all linear combinations of $\ket{t_m}\!\bra{t_m'}$ that are orthogonal to all $S_{\mathrm{tot},k}$.
\end{enumerate}

The structure of the Kossakowski matrix fixed by Eq.(\ref{eq:gat}) then reads
%The above partition of the operator space allows us to obtain the general structure of the Kossakowski matrix for a $SU(2)$ covariant dissipator under this representation. Because the matrix is a linear map only acting on traceless operators, one of the two subspaces related to the trivial representation is removed (leaving only the subspace spanned by $L_S = \ket{s}\!\bra{s} - \frac{1}{3} \sum_m\ket{t_m}\!\bra{t_m}$). Then, the Kossakowski matrix has the form:
\begin{equation}
    \Gamma(t) = \gamma_S(t) \mathbf{I}_1 \oplus \left(\Gamma_V(t) \otimes \mathbf{I}_3 \right) \oplus \gamma_T(t) \mathbf{I}_5 \; ;
\end{equation}
since the matrix $\Gamma_V(t)$ is three-dimensional, once diagonalized it will give at most three independent rates $\gamma_{V,1}(t)$, $\gamma_{V,2}(t)$, and $\gamma_{V,3}(t)$: the number of independent rates in the dissipator is equal to the number of irreps on linear superoperators restricted to traceless operators, namely $N= 1+(1\times3)+1 = 5$.

As anticipated, the conservation of $S_\mathrm{tot}^2$, which imposes strict decoupling of triplet and singlet states,
enforces some further constraints on the structure of the dissipator. In fact, it implies that any transition from $s$ to $t$ is forbidden,
so that the entries of $\Gamma(t)$ acting on, and sending to, the $s\mapsto t$ and $t\mapsto s$ subspaces must be identically zero, 
removing two of the subspaces carrying the spin-1 representation from the operator space partition and collapsing the vector irrep of SU(2) to the single subspace of total spin components. Therefore, the final Kossakowski matrix has in total three distinct eigenvalues and can be written in the form:
\begin{equation}
    \Gamma(t) = \gamma_S(t) \mathbf{I}_1 \oplus \gamma_V(t) \mathbf{I}_3 \oplus \gamma_T(t) \mathbf{I}_5 \; ,
\end{equation}
where $\gamma_S(t)$ is the rate associated to pure dephasing, i.e., to the Lindblad operator proportional to the free system Hamiltonian $H_S$, $\gamma_V(t)$ is the rate associated to three Lindblad operators given by $S_{\mathrm{tot},k}$, and $\gamma_T(t)$ is associated to five Lindblad operators 
in the subspace carrying the spin-2 representation.

\section{Qutrit-boson models}
As further examples, we consider two model where the open system is a three-level system, which allows us to show
how the constraints on the generator do depend on the specific unitary representation of a given group, in this case $G=U(1)$.
Given a microscopic model of the global evolution, the relevant representation is indeed set by the symmetry of the total Hamiltonian
(see Eq.(\ref{eq:uo})).

Hence, take a qutrit that interacts with a bosonic environment
via the global Hamiltonian
\begin{equation}
  H = \omega_{01} \ket{1}\bra{1} + \omega_{02} \ket{2}\bra{2}  +\int d\omega \omega a^{\dagger}_\omega  a_\omega 
  + H_I,\label{eq:h3b}
\end{equation}
where $H_I$ describes the qutrit-boson interaction, and we assume an initial product state
$\rho_{SE}(0) = \rho_S(0)\otimes\rho_E(0)$, with $\rho_E(0)$ diagonal in the Fock basis.

For 
$$
H_I = \int d\omega(\lambda_1(\omega)\ket{1}\bra{0} a_\omega + \lambda_2(\omega)\ket{2}\bra{0} a_\omega + h.c.)
$$
one has the $V$-type three level atom \cite{Paspalakis1998}, where the interaction with the environment induces transitions between
the two excited states and the zero-energy ground state. The total excitation number
$\ket{1}\bra{1}+\ket{2}\bra{2}+N_E$ is conserved and the initial environmental state satisfies 
$[N_E, \rho_E(0)] = 0$, so that the reduced dynamics is $U(1)$-covariant
with respect to $e^{i \varphi X}$, with $X = \ket{1}\bra{1} + \ket{2}\bra{2}$.

As a consequence, $K_S(t)$ is block-diagonal with respect to the decomposition ${|0\rangle}\oplus\mathrm{span}\{|1\rangle,|2\rangle\}$,
but need not be diagonal within the subspace spanned by the excited states, thus allowing for their coherent coupling.
Similarly, the Lindblad operators $L_{\alpha}(t)$ can be traceless 
%block-diagonal, or linear combinations of $|1\rangle\langle0|$ and $|2\rangle\langle0|$, 
%or of their adjoints.
linear combinations of the diagonal elements with $|2\rangle\langle1|$ and $|1\rangle\langle2|$
or linear combinations of, respectively, $|1\rangle\langle0|$ and $|2\rangle\langle0|$,
or of their adjoints (see the paragraph preceding Eq.(\ref{eq:jk})).
We reiterate that these constraints hold not only for a zero-temperature bath, where an exact derivation of the master equation
can be done \cite{Zeng2019}, but for any initial state $\rho_E(0)$ that is diagonal in the Fock basis, in particular
for any finite-temperature Gibbs state. 

The twirl here is also block diagonal, so that coherences
between the excited states can be relevant for first-law thermodynamical quantities, contrary
to those between the ground and an excited state.\\

Setting instead $\omega_{02} = 2 \omega_{01}$ and
$$
H_I=\int d\omega \lambda(\omega)
\left(
S_+a_{\omega}+S_-a_{\omega}^\dagger
\right),
$$
where
$
S_+=\sqrt{2}\bigl(
|1\rangle\langle0|+|2\rangle\langle1|
\bigr)$,
we have the spin-1 generalization of the rotating-wave Hamiltonian.
The corresponding conserved excitation number is $\ket{1}\bra{1} + 2 \ket{2}\bra{2} + N_E$, so that,
for any initial environmental Fock state, we still have $U(1)$-covariance of the reduced dynamics
with respect to $e^{i \varphi X}$, but now with $X = \ket{1}\bra{1} + 2\ket{2}\bra{2}$.
Since now the eigenvalues of $X$ are not degenerate, $K_S(t)$ has to be diagonal; on the other hand, 
since $\ket{1}\bra{0}$ and $\ket{2}\bra{1}$ transform with the same phase $e^{-i \varphi}$ 
under the adjoint action of $e^{i \varphi X}$, the Lindblad operators can be traceless diagonal,
or a linear combination of $\ket{1}\bra{0}$ and $\ket{2}\bra{1}$, or
$\ket{2}\bra{0}$, or their adjoints. 
The twirl here is completely diagonal,
so that only populations are relevant for first-law thermodynamical quantities.

\end{document}